\documentclass[aps,prl,reprint,groupedaddress,floatfix,nofootinbib,amsmath,amssymb]{revtex4-2}
\usepackage[T1]{fontenc}
\usepackage{lmodern,graphicx,xcolor,microtype}
\usepackage{hyperref}
\newcommand{\papertitle}{Tight Bounds on Information Transport in Three-Dimensional Quantum Memories}

\newcommand{\citationname}{Aryaman Katoch}
\newcommand{\institutionname}{Sanskriti School, New Delhi}
\definecolor{linktone}{HTML}{064F72}
\hypersetup{colorlinks=true,citecolor=linktone,urlcolor=linktone,linkcolor=linktone,pdfauthor={Aryaman Katoch}}

\hypersetup{pdftitle={\papertitle}}
\begin{document}
\title{\papertitle}
\author{\citationname}
\affiliation{\institutionname}
\begin{abstract}
In a quantum memory of distance \(d\), a single layer crossing a plane can reveal as much information as \(\Theta(\sqrt d)\) rounds of sustained transport at unit speed. For three-dimensional local commuting-projector codes, we bound the receiving half-space's gain in mutual information with a reference by \(O(A/\sqrt d+AcT/d)\) bits in \(T\) rounds. Here \(c\) bounds signal speed and \(A\) bounds the cross section within causal reach. The code assumptions apply only to the initial encoding. Layer codes attain both scalings. One face reveals \(\Theta(A/\sqrt d)\) logical bits, while counterpropagating blocks deliver \(\Theta(A/d)\) qubits per round in each direction.
\end{abstract}
\maketitle

A three-dimensional memory of \(n\) qubits with local commuting checks can protect at most \(O(n/d)\) logical qubits at distance \(d\) \cite{bpt}. Imagine moving such a memory past a fixed plane at one lattice spacing per cycle. Multiplying this storage density by the area \(A\) suggests a flux of \(O(A/d)\) logical qubits per cycle. Yet the first layer to cross can make \(\Theta(A/\sqrt d)\) logical bits accessible. Why does the same gain not recur with each successive layer?

Bulk storage and logical support bounds \cite{bpt,hp,fhkk} constrain a whole code or its operators. Physical routing and syndrome-extraction bounds charge the connections crossing a cut \cite{routing,dbt}. In modular surface codes, Bell-pair budgets and classical syndrome traffic pose related questions \cite{hill,alf}. The missing quantity for transport is the information that a newly arrived region adds to what the receiver already holds. Summing the contributions of successive faces can count the same information many times. Conversely, a thin slice with little information by itself may complete a register already partly present on the right.

We prove a bound on this gain. Let \(E\) be an untouched reference for any state of the encoded memory. Let \(R\) be the initial right half-space and \(R_T\) all quantum systems and records on that side after \(T\) rounds. In bits,
\begin{equation}
 \Delta I_E\equiv I(E:R_T)-I(E:R)
 \le C_1\frac{A}{\sqrt d}+C_2\frac{AcT}{d}.
 \label{eq:law}
\end{equation}
Here \(C_1,C_2\) depend only on microscopic range and density. The first term is a boundary contribution. Only the second grows with time. They become comparable after a displacement of order \(\sqrt d\). Only the initial code must satisfy the locality and distance conditions. The protocol may subsequently move, measure or discard the code.

\begin{figure}[t]
\includegraphics[width=\columnwidth]{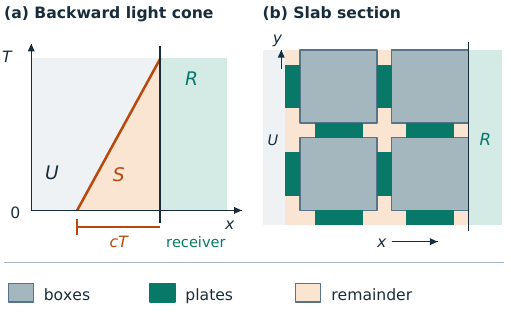}
\caption{Two uses of locality. (a) Only the slab \(S\) and the receiver \(R\) can influence the final right side. (b) Section through a transverse interior. Boxes avoid the distant region \(U\), while trimmed plates avoid \(R\). Each family is correctable by itself. The remaining cells near intersections of gaps account for both terms of Eq.~(\ref{eq:law}).}
\label{fig:slab}
\end{figure}

\emph{Assumptions.}---Use a finite subset of the cubic lattice, with at most \(\nu\) code qubits per unit cell. The code is the full simultaneous \(+1\) space of commuting projectors with coordinate spans at most \(g\). Both \(\nu,g\) are fixed positive integers. Compression of any operator on fewer than \(d\) qubits to the code is scalar. The initial state on the code and \(E\) is otherwise arbitrary. Extra systems can share entanglement across the cut but start jointly independent of this state.

Put the cut between \(x=-1\) and \(0\). A round has backward causal range at most \(c\) along \(x\), including measurements and classical control. This holds for layers of disjoint local channels whose normal ranges sum to at most \(c\). Take \(c,T\) integral. The protocol is trace preserving. Denote by \(S_w\) the cells \(-w\le x<0\), with \(w=cT\). Let \(A\) bound the number of occupied transverse cells in each initial layer of \(S_{\max(w,2g)}\). In a uniform tube this is its cross section. A small aperture at the plane alone does not control a reservoir that widens behind it.

\emph{Conditional slab bound.}---Pulling the receiver back through the circuit gives a channel from \(RS_w\) to \(R_T\) after supplying the independent auxiliaries [Fig.~\ref{fig:slab}(a)]. Data processing gives
\begin{equation}
 \Delta I_E\le I(E:S_w\mid R).
 \label{eq:cone}
\end{equation}
The main result is a bound of the form (\ref{eq:law}) on the right side itself. In particular it covers states whose other logical qubits are fixed or entangled.

First purify the normalized projector onto the code \(\mathcal C\) by \(Q\) and put \(\lambda(B)=I(Q:B)\), \(k=\log_2\dim\mathcal C\). If no check meets both \(B\) and \(B'\), the remaining physical sites separate them in the quantum Markov sense \cite{brown}. This follows by taking the zero-temperature limit of commuting Gibbs states \cite{sm}. Purity and the chain rule give
\begin{align}
 \lambda(B)+\lambda(B^c)&=2k,\nonumber\\
 \lambda(BB')&\le\lambda(B)+\lambda(B').
 \label{eq:sub}
\end{align}
A region is correctable against erasure precisely when its \(\lambda\) vanishes. In the second line the difference of left and right sides is \(I(B:B'|Q)-I(B:B')\). The first term vanishes by duality and separation. Thus separated correctable regions, each with zero \(\lambda\), are jointly correctable.

A box of side at most \(b\) is correctable if \(6\nu gb^2<d\) \cite{bpt,hp}. Indeed its outer shell of thickness \(g\) has fewer than \(d\) qubits. Peeling it leaves a correctable core by induction. The union of core and exterior has information \(2k\) by shell correctability. Since they are separated, Eq.~(\ref{eq:sub}) forces the exterior alone to have \(2k\). This proves the claim.

We will need an exact zero conditional information with \(Q\) to remain zero for \emph{any} encoded input. A local filter on \(Q\) can prepare any desired pure extension of a code state with positive probability, by matching its coefficients in the code basis. Complete the filter to a channel with a success flag. Conditional mutual information cannot increase under this channel on the reference. The chain rule and nonnegativity force it to vanish also on the successful branch. Discarding extra reference systems covers mixed inputs.

\emph{Two families of correctable regions.}---Write \(U\) for the region to the left of \(S=S_w\). Tile \(S\) by boxes \(B\) of linear size at most \(b=\Theta(\sqrt d)\), separated by gaps of width \(g\). Fill the gaps with plates \(P\) trimmed by \(g\) at their edges. Leave a remainder \(F\) [Fig.~\ref{fig:slab}(b)]. Start with a gap at \(U\) and end with a box interval at \(R\). Thus the boxes are separated from \(U\), the plates from \(R\). Within each family the individual pieces are separated and correctable.

These opposite boundary conditions are crucial. Equation~(\ref{eq:sub}) first gives \(I(Q:P|R)=0\). On the other side, purity gives
\begin{equation}
 I(Q:B|RPF)=I(Q:B|U)=0.
\end{equation}
Both zeros transfer to \(E\). Expanding in the order plates, remainder, boxes leaves just
\begin{equation}
 I(E:S|R)=I(E:F|RP)\le2|F|.
 \label{eq:rem}
\end{equation}
No step assumes that the union of boxes and plates is correctable.

For a concrete count take \(b\ge3g\) maximal with \(6\nu gb^2<d\), \(p=b+g\), and \(w\ge2g\). Place \(m=\lceil w/p\rceil\) normal gaps, each followed by an interval of length between \(g\) and \(b\). Such a partition exists since \(2mg\le w\le mp\). In the other directions shift periodic grids of pitch \(p\) independently. In a normal gap a site misses its plate with probability at most \(6g/p\). In the trimmed ends of a normal interval, a site misses its box with probability at most \(2g/p\). Elsewhere a missed site needs a transverse gap and a second transverse gap or trim. These cost at most \(5g^2/p^2\) together. Hence some shift gives
\begin{equation}
 |F|\le\nu A(10mg^2/p+5wg^2/p^2).
\end{equation}
Using \(m\le 1+w/p\) and \(p\ge\sqrt{d/(6\nu g)}\) proves the two scalings. A thinner slab can be enlarged to \(2g\), and bounded distances admit the trivial \(2|S|\) estimate. The finite count, including thin slabs and small distances, gives \(C_1=40\sqrt6\,\nu^{3/2}g^{5/2}\), \(C_2=180\nu^2g^3\) \cite{sm}. In \(D\ge2\) dimensions the two scales are \(A/\xi\) and \(Aw/\xi^2\) with \(\xi=d^{1/(D-1)}\). We establish matching constructions in three dimensions.

\emph{Quantum delivery.}---Suppose \(E\) purifies an \(r\)-qubit maximally mixed logical register, \(I(E:R)=0\), and a decoder confined to \(R_T\) can recover its entanglement with \(E\). Exact recovery requires \(\Delta I_E\ge2r\), hence
\begin{equation}
 rd\le90\nu^2g^3 A(cT+\sqrt d).
 \label{eq:delivery}
\end{equation}
For Bell overlap \(f\), one can replace \(2r\) by \(2rf-h_2(f)\) in the information test \cite{sm}. Indeed, testing the Bell projector on the decoded pair has probability \(f\), compared with \(4^{-r}\) on the product of its marginals. Data processing of relative entropy gives the claim. The decoder defines recoverability. Its running time is not included. Opposite directions use separate references because the information of a joint purifier can have zero net change during an exchange.

\begin{figure}[t]
\includegraphics[width=\columnwidth]{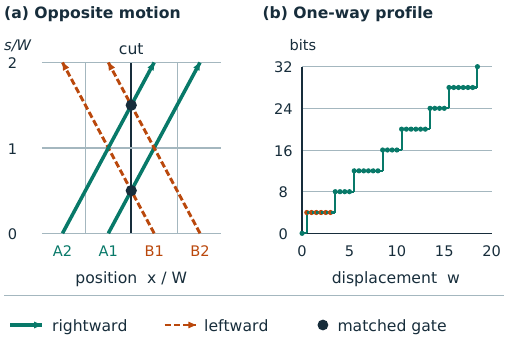}
\caption{Transfer by motion. (a) Block centers for even width \(W\). Only designated partners interact at the black dots. Other crossings use separate local slots. (b) Exact gain \(I(Q:S_w|R)\) for a train of four eight-sheet blocks initially left of the cut, sampled every half spacing. A leading face supplies four bits. Completing that block brings the total to eight. The staircase uses binary ranks, with no fitted parameters.}
\label{fig:move}
\end{figure}

\emph{What one face contains.}---Layer codes \cite{layer} from good sparse inputs \cite{pk} have \(N\) sheets, width \(W=\Theta(N)\), height \(H=\Theta(N)\), \(k=\Theta(N)\) logical qubits and distance \(d=\Theta(N^2)\). Every logical \(Z\) has a representative in every fixed-\(x\) column \cite{katoch}. The face area is \(NH=\Theta(d)\). Swap the leading column of a block on the left into unused sites on the right. For the normalized code state the gain is exactly \(k\) bits. Both the moved column and the remaining block distinguish the full \(Z\) label, so both have at least \(k\) bits of reference information. Their sum is \(2k\). Further columns give no gain while a complete column remains behind. This accounts for the plateaus of Fig.~\ref{fig:move}(b).

This first step shares a classical label. The quantum version of the boundary term depends on the initial correlations allowed by Eq.~(\ref{eq:delivery}). Place an encoded register on the right, masked by a uniformly random logical Pauli \(X^aZ^b\) \cite{pad}. Store its \(2k\) key bits as logical \(Z\) labels of two left blocks. Averaging the Pauli leaves the right side independent of \(E\). Moving both key columns in parallel permits perfect recovery of \(k\) qubits on the right. The area is still \(\Theta(d)\), and the gain is \(2k\) bits. In logical coordinates the initial encoding can be written as
\begin{equation}
 |\psi\rangle\longmapsto 2^{-k}\!\!\sum_{a,b\in\mathbb F_2^k}
 |a,b\rangle_{\rm left}\, (X^aZ^b|\psi\rangle)_{\rm right}.
\end{equation} This example requires a previously positioned encrypted register. It establishes no one-round protocol for an independently supplied input on the left.

\emph{Sustained transport.}---For such an independent input, pack blocks along \(x\). In each cycle swap every role into an empty slot in the next cell, alternating two sets of slots. A second train travels in the opposite direction on separate slots. After \(s\) cycles the rightward train has delivered \(\lfloor s/W\rfloor\) full blocks per lane. With \(A/(NH)\) lanes this gives, in each direction for \(s\ge W\),
\begin{equation}
 r=\frac{A}{NH}\left\lfloor\frac{s}{W}\right\rfloor k
   =\Theta(As/d).
\end{equation}
In cell coordinates with the cut at \(-1/2\), rightward block \(j\ge1\) occupies the half-open interval \([s-jW,s-(j-1)W)\). For even \(W\), its leftward partner occupies \([(j-1)W-s,jW-s)\). They coincide at \(s=(j-1/2)W\). Consecutive matched encounters are \(W\) cycles apart. The distinction between a cycle and a circuit layer costs a constant factor. Transport and transversal gates have experimental precedents \cite{blue}. Here their role is to match a converse for arbitrary causal dynamics. When designated opposite blocks coincide, one may also apply a transversal controlled-NOT (CNOT) [Fig.~\ref{fig:move}(a)]. This is a separate gate schedule. Equation~(\ref{eq:delivery}) counts recoverable registers.

With perfect encoded inputs and an ideal final decoder, pure transport retains exponentially small failure probability for polynomial-size experiments at sufficiently weak local stochastic Pauli noise. In moving coordinates a faulty swap into a fresh slot affects one continuing wire. Repeated syndrome differences give a bounded-degree graph of fault locations \cite{gott,sm}. A harmful connected component requires \(\Omega(d)\) locations, at least half faulty under minimum-weight inference. This also works for one matched CNOT per block with joint decoding. It assumes local couplers for each translated check and reliable syndrome records after acquisition.

\emph{Static access and block size.}---The number \(s_0\) of independent sector bits perfectly readable on both sides at one time obeys a different bound. Markov separation localizes their entire label to the last \(g\) layers on the left. At least \(d\) sites are needed for one bit. To see this, take equal-rank orthogonal sectors of the full code, with uniform label \(J\). Let the right measurement prepare their ensemble on the left. Conditioning on the strip removes any further information the deep left has about \(J\), by Markov separation. Thus the strip's Holevo information equals \(H(J)\), which forces orthogonal supports \cite{sm}. Separated correctable squares of side proportional to \(\sqrt d\) leave only \(O(A/\sqrt d)\) corridor sites. Adding a corridor qubit to a correctable union can reveal at most two bits. This gives
\begin{equation}
 A_{\min}(s_0,d)\asymp\max\{d,s_0\sqrt d\},\quad s_0>0.
 \label{eq:static}
\end{equation}
The minimum requires at least \(s_0\) bits and distance at least \(d\) at fixed locality bounds admitting the construction. At \(s_0=\Theta(\sqrt d)\), disjoint supports would cost at least \(s_0d\) sites. Saturation requires \(\Omega(\sqrt d)\) supports per site on average. Independent copies of the face construction attain the scaling along the stated distance family. A reflected join of two initially separate blocks realizes the same multiplicity. It measures exactly the matched logical parities up to a known Pauli, preserves \(d_Z\), and at least doubles \(d_X\) \cite{sm}. The common bits are the surviving labels within a fixed parity branch.

Explicitly, reflect the right block in the normal direction, continue the sheets through a gap of \(h\) columns and keep both copies of the transverse check planes. Folding a \(Z\) error onto the left and collapsing the gap cannot increase weight. The pullback of an old \(X\) check is a product of joined checks, since internal links cancel in pairs. The pullback of each horizontal logical test is a full-width test. A nontrivial joined \(Z\) error therefore remains nontrivial after folding. Conversely a shortest old \(Z\) error fits on the left. A joint \(X\) logical must pair with equivalent \(Z\)'s in both blocks, so each restriction is nontrivial. At \(h=0\) an old \(X\) and its reflection give the matching upper bound.

The channel statement also requires checking the information left in the measurement record. Modulo old checks the measured subgroup consists of exactly \(k\) matched products. After a fixed outcome the computational basis strings on the fresh qubits form an affine space. Summing the phases from the final \(X\) readouts over that space leaves just a known Pauli on the projected input. No further logical information is revealed, including for inputs entangled with a reference \cite{sm}. This join measures the whole matched family. It does not provide arbitrary subset control.

An optimally packed cube of side \(L\) has \(k=\Theta(L^3/d)\). Sharing all its labels through one face at comparable distance then forces \(L=O(\sqrt d)\). Even one label needs \(L=\Omega(\sqrt d)\). Thus full simultaneous access selects \(L=\Theta(\sqrt d)\) and \(k=\Theta(\sqrt d)\). Parallel and transversal surgery \cite{parallel,cowtan} have different connectivity and timing assumptions. If each isolated parity window keeps its independent half-logicals shared for \(\Omega(d)\) rounds, multiplying the static count by \(T\) limits the number of these parities to \(O(AT/d^{3/2})\). The residence assumption is essential \cite{sm}. This addresses the static part of the slab question in Ref.~\cite{katoch}. The static law and the transport bound answer distinct questions. A stationary block can share \(k\) labels indefinitely while \(\Delta I_E=0\).

\emph{Finite checks.}---We recomputed 47,516 slab configurations across 35 layouts, including 39,857 with positive gain. The computations use binary elimination, Stim \cite{stim}, and exhaustive searches. After replacing area by the largest population in a unit-thick layer, coefficients \(0.10\) and \(0.45\) fit every tested slab \cite{sm}. These empirical constants depend on normalization. The sample includes ten periodic toric controls outside the single-cut hypotheses. Several inputs use conservative distance upper bounds. On a six-sheet block, all ten phenomenological Bell and moving-gate sector tests have undetected fault distance seven. Changing one star order in a separate gate-level face merge lowers its detector distance from seven to six. Memory performance under repeated noisy extraction \cite{su} is a separate observable.

The length \(\sqrt d\) has two roles. It is the size of a dense block whose full label fits on one face, and the displacement at which sustained transport overtakes the initial boundary contribution. Instantaneous classical signaling across the cut invalidates the light-cone step. The result places no universal bound on arbitrary logical gates per round.

\emph{Acknowledgments.}---Codex assisted with manuscript organization, language editing, figure preparation, and scripts from the supplied research materials and numerical data.

\emph{Data availability.}---Source code, circuits and exact results accompany the Supplemental Material \cite{sm}.

\end{document}


\thispagestyle{plain}
\begin{center}
{\large Supplemental Material for}\\[5pt]
{\Large\bfseries \displaypapertitle\par}\vspace{10pt}
{\large \citationname}\\[3pt]
{\itshape \institutionname}
\end{center}

\noindent\lab{Proved} denotes a deduction under explicit hypotheses. \lab{Tested} denotes a finite computation. Start with \hyperlink{S12}{S12--S14} for the causal bound, \hyperlink{S15}{S15--S16} for motion, and \hyperlink{S17}{S17--S19} for tests and timing. S1--S3 treat static access, \hyperlink{S4}{S4--S7} the join, and \hyperlink{S8}{S8--S11} its finite tests. Entropies are in bits.

\pdfbookmark[1]{S1. From two readouts to one strip}{secS1}\begin{center}{\large\bfseries S1.\quad From two readouts to one strip}\end{center}
\noindent\lab{Proved}\quad Let \(P=\sum_j P_j\) be the full nonzero code projector, partitioned into \(2^r\) orthogonal equal-rank projectors. Write \(\rho=P/\Tr P\). Measuring the transposes of \(P_j\) in the code basis of a maximally entangled reference \(Q\) prepares the ensemble \(\{p_j=2^{-r},\rho_j=P_j/\Tr P_j\}\). Thus its classical label \(J\) satisfies \(I(J:B)\le I(Q:B)\) on every physical region \(B\). A fixed check sign may be known. Both readers must infer \(J\) from the specified physical systems alone.

\thm{Separation without singular logarithms}
Partition all physical systems into \(U,F,V\) with no projector meeting both \(U\) and \(V\). Split the sum of check penalties \(\identity-P_{\rm check}\) as \(H_{UF}+H_{FV}\), assigning terms on \(F\) just once. For finite \(\beta>0\) put \(a=2^{-\beta H_{UF}}\), \(b=2^{-\beta H_{FV}}\), \(\bar a=\Tr_U a\), \(\bar b=\Tr_V b\). These operators commute pairwise where needed. For example, tracing \([a,b]=0\) over \(V\) gives \([a,\bar b]=0\), then tracing over \(U\) gives \([\bar a,\bar b]=0\). With \(Z=\Tr(ab)\), the full state and three marginals are
\begin{equation}
 \rho_\beta=ab/Z,\quad \rho_{\beta,UF}=a\bar b/Z,\quad
 \rho_{\beta,FV}=\bar a b/Z,\quad \rho_{\beta,F}=\bar a\bar b/Z.
\end{equation}
All are positive definite. Taking logs of these products gives
\(\log\rho_\beta+\log\rho_{\beta,F}=\log\rho_{\beta,UF}+\log\rho_{\beta,FV}\), with identities implicit. Taking the expectation proves zero conditional mutual information. In finite dimension \(\rho_\beta\to\rho\), so entropy continuity proves \(I(U:V|F)_\rho=0\) \cite{markov}. Selecting an arbitrary subspace of the ground space could invalidate this limit.

\thm{Localization}
For a perfect right measurement with effects \(E_j\), positivity of \(E_j\) and \(\identity-E_j\) implies \(E_jP_i=\delta_{ij}P_i\). Tracing out \(R\) therefore gives the sector ensemble on \(LW\) regardless of instrument. The left readout and data processing give \(I(LW:J)=r\). Separation gives \(I(L:J|W)\le I(L:R|W)=0\), hence \(I(W:J)=r\).

Write \(\sigma_j=(\rho_j)_W\) and form the block row \(T=[\sqrt{p_j}\sqrt{\sigma_j}]_j\). The Gram matrix \(G=T^\dagger T\) has the nonzero spectrum of \(TT^\dagger=\rho_W\). Pinching \(G\) to its diagonal blocks increases entropy by \(H(J)-I(W:J)\). This increase is the relative entropy to the pinched matrix, zero only if \(G\) was block diagonal. Hence \(\sqrt{\sigma_i}\sqrt{\sigma_j}=0\) for \(i\ne j\). Measuring the orthogonal supports reads \(J\) perfectly, including on every pure state in each sector.

\sect{S2}{Finite constants and imperfect inference}
\lab{Proved}\quad Put \(\lambda(U)=I(Q:U)\), \(\Delta(U,V)=I(U:V|\overline{UV})_\rho\), where the bar denotes the physical complement. For disjoint \(U,V\), purity on the physical system and \(Q\) gives
\begin{equation}
 \lambda(UV)-\lambda(U)-\lambda(V)
 = I(U:V|Q)-I(U:V)=\Delta(U,V)-I(U:V).
 \label{eq:union}
\end{equation}
If \(|U|<d\), compression of each operator on \(U\) to the code is scalar. Its matrix elements in a code basis thus vanish off diagonal and agree on the diagonal. Expanding the purified state in that basis gives \(\rho_{QU}=\rho_Q\otimes\rho_U\). Equation~(\ref{eq:union}) and S1 now show inductively that \(\lambda\) vanishes on any union of such sets with no check meeting two members.

\thm{Geometry}
Use a coordinate cut on a finite subset of \(\mathbb Z^D\), \(m=D-1\ge1\), without a wraparound connection bypassing the cut. The last \(g\) layers \(W\) on the left are padded with empty cells if necessary. Take
\begin{equation}
 b=\left\lfloor\big[(d-1)/(\nu g)\big]^{1/m}\right\rfloor,\quad
 q=1-\left(\frac{b}{b+g}\right)^m,\qquad
 r\le\min\{|W|,2q|W|\}.
 \label{eq:finite}
\end{equation}
In each tangential direction take \(b\) consecutive residues modulo \(b+g\). Their Cartesian product gives islands \(U_i\) through the strip with \(|U_i|\le\nu g b^m<d\). No check meets distinct islands. For independent uniform shifts the complementary corridors \(C\) contain exactly \(q|W|\) qubits in expectation, counting each occupied site separately. Choose a shift no worse than average. Empty, partial and disconnected intersections require no correction. At \(b=0\) take \(C=W\). Now \(I(U:J)=0\) for \(U=\bigcup_i U_i\), and \(I(C:J|U)\le 2|C|\) by the two bounds on conditional entropy of \(C\). Also \(I(W:J)\le S(W)\le|W|\). Since \(\nu g(b+1)^m>d-1\) is integral, \(b+g\ge(d/\nu g)^{1/m}\). Thus \(q\le mg/(b+g)\) and for \(r>0\)
\begin{equation}
 A\ \ge\ \frac{1}{\nu g}\max\left\{d,\frac{r d^{1/m}}{2mg(\nu g)^{1/m}}\right\}.
\end{equation}
The first term follows from \(\lambda(W)>0\). For \(r=0\) there is no such term.

\thm{Defects and erroneous guesses}
For any isometric encoding use the ensemble of S1 and separate local measurements with independent auxiliaries and no communication. Let \(X,Y\) guess the same \(r\)-bit label on \(LW,R\), with actual errors \(e_L,e_R\), possibly correlated. For \(r\ge1\), write \(f_r(e)=h_2(e)+e\log_2(2^r-1)\). For any partition of \(W\) into \(C,U_1,\ldots,U_s\) and \(U_{<i}=\bigcup_{j<i}U_j\),
\begin{align}
 r\le{}&2|C|+\Delta(L,R)+\sum_i[\lambda(U_i)+\Delta(U_i,U_{<i})]\nonumber\\
       &+ f_r(e_L)+2f_r(e_R).
 \label{eq:defect}
\end{align}
Indeed \(r-H(J|X)-H(J|Y)\le I(X:Y)\) by expanding \(I(XJ:Y)\) two ways. This is at most \(I(LW:Y)\le I(W:Y)+\Delta(L,R)\), evaluating the physical marginal with \(J\) ignored. Further \(I(W:Y)\le I(W:J)+H(Y|J)\). Revealing the error indicator bounds each conditional entropy by its respective \(f_r\). Finally \(I(W:J)\le 2|C|+\lambda(U)\) and Eq.~(\ref{eq:union}) telescopes. For error upper bounds truncate each at \(1-2^{-r}\) before using \(f_r\), its maximum occurring there. Physical gate errors do not supply these logical error bounds.

\sect{S3}{Pauli classes, overlap, and bridges}
\lab{Proved}\quad For a CSS code generated by local \(X\) and \(Z\) checks, let \(z_j^L,z_j^R\) represent the same \(Z\) class on \(LW,R\), respectively. Assume \(r\) such classes are independent. Use binary vectors with known signs removed. The sum \(z_j^L+z_j^R\) is a pure \(Z\) stabilizer, hence a sum of \(Z\) check rows. Split that sum into \(a_j\), the chosen rows meeting \(L\), and \(b_j\), the others. Then
\begin{equation}
 w_j=z_j^L+a_j=z_j^R+b_j
\end{equation}
has support in \(W\) by the first expression excluding \(R\) and the second excluding \(L\). It represents the same logical class. Choose the grid of S2 with \(d_Z\), the minimum weight of a nontrivial pure \(Z\) logical. If a linear combination of \(w_j\)'s vanishes on \(C\), each island restriction commutes separately with every \(X\) check. Its weight is below \(d_Z\), so it is a stabilizer. Independence forces the combination to be trivial. Therefore
\begin{equation}
 r\le |C|\le q|W|,\qquad |W|\ge d_Z\quad(r>0).
\end{equation}
Interchanging \(X,Z\) gives the dual bound. The improvement over S2 uses a classical restriction map on a chosen space of representatives modulo the independence test. We did not assume a local classical code whose words are all possible strip configurations.

\thm{Overlap is necessary}
For any perfect bit readouts on \(W\), choose one support \(S_j\) per bit of a bijective labeling of the sectors. The corresponding binary effect has nonscalar compression to the code. Hence \(|S_j|\ge d\). If \(c(q)\) counts supports containing qubit \(q\), then
\begin{equation}
 \max_{q\in W}c(q)\ge |W|^{-1}\sum_{q\in W}c(q)
 = |W|^{-1}\sum_j|S_j|\ge rd/|W|.
\end{equation}
This is independent of the chosen labeling. At \(|W|=\Theta(d)\), a constant fraction of sites must have load \(\Omega(r)\) since \(c(q)\le r\). These are support incidences, with no scheduling interpretation.

\thm{Nonplanar separators}
More generally take any partition \(L,W,R\) with no check meeting both \(L\) and \(R\). Suppose \(|W\cap B|\le c b^{D-1}\) for every axis-aligned box \(B\) of \(b\) cells per side and integer \(b\ge1\), with \(c\) a fixed positive integer. Set \(b=\lfloor[(d-1)/c]^{1/(D-1)}\rfloor\). Intersect \(W\) with a shifted grid of ambient \(D\)-cubes of side \(b\) and gap \(g\). Equation~(\ref{eq:union}) applies to these intersections. Now \(q=1-[b/(b+g)]^D\), so \(r d^{1/(D-1)}\le 2Dg c^{1/(D-1)}|W|\), including \(b=0\). This bounds population. A projected area estimate needs a further relation between area and population.

\thm{Separate gauging graphs}
Suppose each parity has a separate graph with vertex checks acting by \(Z\) on incident link qubits and optional endpoint ports \cite{gauging,layerft}. Multiplying all left vertex checks cancels internal links. If the left port product is a nontrivial surviving half logical, the crossing links alone represent it and number at least \(d_Z\). Disjoint link sets within a constant thickness therefore require area \(\Omega(rd_Z)\). A comparison of order \(\Theta(rd_Z)\) also assumes \(\Theta(d_Z)\) sites per support and efficient packing. This argument places no such cost on schemes using overlapping supports.

\thm{Length and time}
If the readout supports leave \(\ell\) complete layers between them, choose \(\lfloor\ell/g\rfloor\) disjoint strips there. Each readout still works on its enlarged side. Sum the population bounds, even for variable cross section. For \(\ell<g\) this charges no intervening sites. A separating cut may still charge endpoint sites. Separately, on \(T\) rounds each satisfying the three-dimensional hypotheses, \(\sum_t r_t=\sum_i\tau_i\) by double counting jointly readable independent labels. Thus \(\sqrt d\sum_i\tau_i=O(TA)\) for uniform minimum distance and maximum area. A transversal gate between interleaved codes need never produce such labels on opposite sides of a plane.

\sect{S4}{An explicit lattice and all junction checks}
\lab{Proved}\quad We give a binary realization of the layer construction \cite{layerft,lc}. All indices start at zero. Here \(A\) denotes a matrix. Let \(A=H_X\) and \(B=H_Z\) have \(N\) columns, independent rows within each matrix, and \(AB^t=0\). Write \(m_X,m_Z\) for the row counts. Use distinct integer heights \(z_a\) for rows \(a\in A\) and distinct columns \(x_b\) for \(b\in B\). The width \(W_0\) and height \(H\) accommodate all planes. With coordinates \((x,i,z)\) and sheet index \(0\le i<N\), the following sites specify the block. 
\begin{center}
\begin{tabular}{@{}lll@{}}
\toprule
Site & Coordinate & Multiplicity per sheet or plane\\\midrule
Data vertex \(d_{i,x,z}\) & \((x,i,z)\) & \(W_0 H\) per sheet\\
Filler \(f_{i,x,z}\)& \((x+1/2,i,z+1/2)\) & \((W_0-1)(H-1)\) per sheet\\
\(A\)-gap \(g^a_{i,x}\)& \((x,i+1/2,z_a)\)& \((N-1)W_0\) per \(a\)\\
\(A\)-link \(h^a_{i,x}\)& \((x+1/2,i,z_a)\)& \(N(W_0-1)\) per \(a\)\\
\(B\)-gap \(g^b_{i,z}\)& \((x_b,i+1/2,z)\)& \((N-1)H\) per \(b\)\\
\(B\)-link \(v^b_{i,z}\)& \((x_b,i,z+1/2)\)& \(N(H-1)\) per \(b\)\\\bottomrule
\end{tabular}
\end{center}
A vertex runs over \(0\le x<W_0\), \(0\le z<H\). Each midpoint needs both endpoints. Coincident \(A\)- and \(B\)-gap sites are distinct qubits. A fixed enlargement of the unit cell separates species if desired. For any binary rows \(s,t\) write
\begin{equation}
 F_{st}(i)=\sum_{j<i}s_jt_j\pmod 2.
\end{equation}

\thm{Sheet checks}
An \(X\) check on a vertical edge acts on both endpoints, both incident fillers where present, and \(v^b_{i,z}\) when \(x=x_b\) and \(b_i=1\). A \(Z\) check on a horizontal edge uses the endpoints, incident fillers and \(h^a_{i,x}\) when \(z=z_a\) and \(a_i=1\).

\thm{Plane checks}
On \(A\) use a \(Z\) check on the four links of every elementary face of the \(i,x\) grid. The \(X\) star at \((i,x)\) uses all incident links, the vertex \(d_{i,x,z_a}\) if \(a_i=1\), and \(g^b_{i-1,z_a}\) at \(x=x_b\) if \(F_{ab}(i)=1\). On \(B\) use \(X\) faces in the \(i,z\) grid. The \(Z\) star at \((i,z)\) uses incident links, \(d_{i,x_b,z}\) if \(b_i=1\), and \(g^a_{i,x_b}\) at \(z=z_a\) if \(F_{ab}(i+1)=1\). Orthogonality implies \(F_{ab}(0)=F_{ab}(N)=0\).

\thm{Commutation}
A perpendicular pair of sheet edges sharing a vertex also shares exactly one filler. A face meets a star of its own plane evenly. A selected sheet edge and opposite star share a vertex and the lifted link. For opposite stars crossing on sheet \(i\), the overlap parity is \(a_i b_i+F_{ab}(i)+F_{ab}(i+1)=0\). An \(A\) star on \(i+1\) and \(B\) star on \(i\) share either both gap qubits or neither. A star or sheet edge touching a face outside its own grid has the same Pauli type as that face. All remaining opposite-type overlaps vanish. The density is bounded, check weights are at most six and each coordinate span is at most one.

\setlength{\intextsep}{5pt}
\begin{figure}[!ht]
\centering
\includegraphics[width=.59\linewidth]{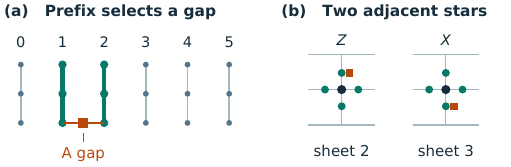}
\caption{\small (a) One all-ones \(A\)-plane gap joins the vertical traces for \(e_1+e_2\). (b) At an all-ones crossing \(F(3)=1\). Both stars take a gap from the other plane (square, offset for clarity).}
\end{figure}

\sect{S5}{Rank, pairing, and distance without a reader hypothesis}
\lab{Proved}\quad A sheet before adding planes has \(W_0(H-1)\) vertical and \((W_0-1)H\) horizontal checks. Independence follows from the endpoint incidences on disjoint lines of each type. The check count is one less than the site count. A horizontal \(X\) line and a vertical \(Z\) line pair once.

\thm{Rank increment}
A connected rectangular plane has \(v\) vertices and \(e\) links. Its star incidences have rank \(v-1\) because only a constant vertex assignment has zero gradient. The \(e-v+1\) bounded face cycles are independent by peeling the exterior and therefore span the cycle space. Checks of the star type already present remain unchanged. Among the new stars only the product of all stars eliminates every new link. For the opposite type, project the enlarged check span to old sites. Its image is exactly the old span. Its kernel consists of new-link cycles because commutation with every star enforces even incidence, and the faces supply every cycle. Thus the rank gain is \(e\) plus one precisely when the product of all stars is independent of the old checks.

Add the \(A\) planes first. A star product imposes its horizontal row on the sheets. Before its addition a vertical test for some word orthogonal to all previous rows pairs oddly with this new row, by row independence. Use the following tests with only the planes present at each step,
\begin{align}
 \overline Z_v(x)&=\prod_{i,z} Z(d_{i,x,z})^{v_i}
    \prod_{a,i} Z(g^a_{i,x})^{F_{av}(i+1)},\qquad v\in\ker A,\\
 \overline X_u(z)&=\prod_{i,x} X(d_{i,x,z})^{u_i}
    \prod_{b,i} X(g^b_{i,z})^{F_{ub}(i+1)},\qquad u\in\ker B .
\end{align}
For \(\overline Z_v\) an \(A\) star in its slice sees parity \(a_iv_i+F_{av}(i)+F_{av}(i+1)=0\). A vertical edge sees zero or two vertices and a \(B\) face sees no selected site. The dual statements hold for \(\overline X_u\). Intersection is solely on selected data vertices and has parity \(u\cdot v\). The pair of quotients
\begin{equation}
 \ker B/\row A,\qquad \ker A/\row B
\end{equation}
has a perfect pairing because \((\ker B)^\perp=\row B\) and likewise for \(A\). Before adding \(B\), the paired tests exhaust the \(N-m_X\) logicals by the rank count. The next \(B\) star product is exactly \(\overline Z_b(x_b)\) on old sites. A new independent row pairs with some remaining \(u\). A dependent row pairs trivially with the complete old \(X\) basis and adds no constraint. After either step the quotient dimensions again equal the logical count. Induction proves completeness. In particular row words and differences of parallel tests pair trivially with a complete dual basis and are stabilizers. Thus \(k=N-m_X-m_Z\) before duplication.

\thm{Distance}
For a nontrivial pure \(Z\) logical at a fixed test height, collect its data hits as singleton words and its hits on \(g^b_{i,z}\) as prefixes of \(b\) through index \(i\). Their sum has the same pairing with every \(u\in\ker B\) as the original logical has with \(\overline X_u(z)\). It is in \(\ker A\) since rows of \(A\) give trivial tests. It lies outside \(\row B\) by completeness. If input row weights are at most \(w\ge1\), at least \(d_{Z,\rm in}/w\) hits occur at each height. Distinct heights are disjoint. Dualizing proves
\begin{equation}
 d_Z\ge H d_{Z,\rm in}/w,\qquad d_X\ge W_0 d_{X,\rm in}/w.
\end{equation}
The dual sum uses singleton data hits and prefixes of \(a\) on \(A\)-gaps at each fixed column. For good sparse inputs \cite{good}, the matching upper bounds follow from the displayed tests of weight \(O(N^2)\) when \(W_0,H=\Theta(N)\).

\sect{S6}{The measured operators and the release channel}
\lab{Proved}\quad Set \(L_x=2W_0+\ell\), with \(\ell\ge0\) additional data columns. Keep the left copy unchanged and embed the right by \(x\mapsto L_x-1-x\), including midpoints. Continue the sheets and \(A\) planes across the interval. Keep the two sets of transverse \(B\) planes at \(x_b\) and \(L_x-1-x_b\). The added qubit count is exactly
\begin{align}
 n_{\rm add}={}&\ell\,[NH+(N-1)m_X]\nonumber\\
              &+(\ell+1)[N(H-1)+Nm_X].
 \label{eq:added}
\end{align}
The first term counts data and \(A\)-gap qubits in the inserted columns. The second counts fillers and \(A\)-links on the intervening intervals. Every old \(Z\) check persists. Each old \(X\) check either persists or gains only new \(X\) factors. The extra \(X\) checks entirely within the gap act on fresh sites. Hence preparation of all fresh qubits in \(\lvert+\rangle\) satisfies the joint \(X\) constraints on every old code state.

\thm{Which old operators are measured?}
By S5 the duplicate \(B\) planes add no independent logical row. The joint code has \(k\) logical qubits. For each \(v\), the product \(\overline Z_v^L\overline Z_v^R\) is a joint stabilizer by slice equivalence. A conjugate full-width \(X\) test has odd intersection with either nontrivial member for a suitable \(u\). Consider any pure \(Z\) product of the joint checks acting trivially on the fresh qubits. On the old qubits it commutes with every old \(X\) check by lifting. Its logical classes \(v_L,v_R\) must have \(u\cdot(v_L+v_R)=0\) for all \(u\in\ker B\), because the joint \(X\) tests restrict to the two old tests. Thus \(v_L=v_R\) modulo \(\row B\). The measured old subgroup modulo old checks is exactly the \(k\)-dimensional diagonal subgroup.

\thm{No additional information in the record}
Write the matrix of joint \(Z\) checks as \([M\ E]\) in old and fresh coordinates. On an old computational word \(x\) with new link and vertex bits \(y\), the outcome \(s\) requires \(Ey=s+Mx\). There are no solutions unless \(\lambda^t(s+Mx)=0\) for every \(\lambda\in\ker E^t\). By the preceding paragraph these are just the already known checks and the matched parities. Otherwise the number of solutions is \(2^{\dim\ker E}\), independent of \(x\).

Measuring all fresh qubits in \(X\) with record \(t\) weights each solution by \((-1)^{t\cdot y}\). The sum on the affine solution space vanishes unless \(t=E^t h\). For a possible \(t\) it equals \(2^{\dim\ker E}(-1)^{h\cdot(s+Mx)}\). The data-dependent factor is a known Pauli \(Z(M^t h)\). Changing \(h\) by a vector of \(\ker E^t\) changes only a scalar on the projected subspace. For \(f\) fresh sites, preparation and release supply \(2^{-f}\). The unnormalized Kraus operator on the old code is therefore
\begin{equation}
 K_{s,t}=2^{-\operatorname{rank}E}(-1)^{h\cdot s} Z(M^th)\,\Pi_{p(s)},\quad
 \Pi_p=\prod_{j=1}^k\frac{\identity+(-1)^{p_j}\overline Z_j^L\overline Z_j^R}{2}.
\end{equation}
The pair \((s,t)\) is the complete record. For fixed parities, allowed \(s\)'s are one coset of \(\operatorname{im}E\) since the binary consistency constraints depend on \(x\) only through these parities and old checks. There are \(2^{\operatorname{rank}E}\) choices each for \(s,t\). Hence the squared scalar factors sum to one in each branch. Removing the known Pauli gives precisely the parity projection. The calculation is linear in old amplitudes and remains valid with an external reference. A consistent signed joint sector has the same distance by Pauli conjugation (choose a dual to an independent check basis). For \(\ell>0\), the full-width \(X\) test uses sites inside the gap. The bare product of the two old \(X\) tests alone need not survive.

\sect{S7}{A weight-nonincreasing reflection and sharpness}
\lab{Proved}\quad We give the folding map on errors explicitly. Define
\begin{equation}
 \phi(x)=\min\{x,W_0-1,L_x-1-x\},\qquad 0\le x<L_x
\end{equation}
on integer columns. The linear map \(\pi\) sends each single-site \(Z\) vector to a single-site vector of the original block or to zero, as follows.
\begin{itemize}\setlength\itemsep{1pt}
\item Map a data vertex and an \(A\)-gap at column \(x\) to the same type at \(\phi(x)\), preserving sheet, gap, row and height labels.
\item For a filler or \(A\)-link between \(x\) and \(x+1\), use the interval between \(\phi(x)\) and \(\phi(x+1)\). Send a collapsed interval to zero.
\item Map the two copies of a \(B\) plane link by link to their common original, preserving both the sheet and the height indices.
\end{itemize}
All sums are binary. Hence \(\wt(\pi e)\le\wt(e)\). Let \(\pi^t\) be the pullback of binary test vectors. For a vertical \(X\) edge at column \(j\), take the product of the joined vertical checks at all \(x\in\phi^{-1}(j)\) with identical sheet and height. Only the boundary column has a contiguous multi-column fiber. Each intervening filler there occurs twice and cancels. The other fibers consist of mirror pairs. The outer fillers and any \(B\)-plane lifts are precisely the pullback of the original check. For an \(A\) star the same product cancels the internal \(A\)-links and retains the required gap factors. For a \(B\)-plane face use the two copies of that face. These exhaust all old \(X\) generators, including boundary generators.

The pullback of every \(\overline X_u(z)\) is the corresponding full-width test. If \(e\) is a joint \(Z\) centralizer, \(\pi e\) commutes with the old \(X\) checks. If \(e\) represents a nontrivial logical class, it pairs oddly with some full-width test, so \(\pi e\) represents a nontrivial old logical. Conversely a shortest old \(Z\) logical embedded on the left commutes with all joint \(X\) checks and pairs oddly with a full-width test. Therefore
\begin{equation}
 d_Z^{\rm joint}=d_Z^{\rm block}.
\end{equation}
A joint nontrivial \(X\) must anticommute with equivalent left and right \(Z\) tests. The two restrictions commute with the old \(Z\) checks and are individually nontrivial. This proves \(d_X^{\rm joint}\ge2d_X^{\rm block}\). At \(\ell=0\), two reflected copies of a shortest \(X\) logical commute with each new \(Z\) generator because the two boundary incidences agree. Indeed each new horizontal sheet check sees a pair of matched vertices and each new plane face sees a pair of matched gap links. The remaining factors are fresh. Each copy pairs with a left or right test, giving equality.

\thm{Scales attained}
For \(W_0,H=\Theta(N)\) and a good input, set \(d_*=\min(d_X^{\rm block},d_Z^{\rm block})=\Theta(N^2)\). The joined distance lies between \(d_*\) and \(d_Z^{\rm block}=\Theta(d_*)\). A single pair has \(k=\Theta(\sqrt{d_*})\) common bits, area \(\Theta(d_*)\), and added volume \(\Theta((1+\ell)d_*)\). Take \(\lceil r/k\rceil\) independent pairs to support at least \(r\) bits with area \(\Theta(\max\{d_*,r\sqrt{d_*}\})\). The bridge cost for \(\ell\ge g\) matches the lower bound up to constants. Keep a constant buffer between tiles. Tiling does not change minimum distance and multiplies both encoded and physical counts by the number of tiles. For \(\ell=O(N)\), \(n=\Theta(Kd_*)\) with \(K=k\lceil r/k\rceil\). For the bridge lower bound count only strips strictly between the readouts. The cost in Eq.~(\ref{eq:added}) also counts the boundary intervals, a constant-factor change for \(\ell\ge g\). No interpolation between unrelated input lengths or restriction to exactly \(r\) active products is needed.

\sect{S8}{Finite lattice certificates}
\lab{Tested}\quad All rows of Table~\ref{tab:finite} were generated and checked by binary elimination. In family E the input \(A=B\) has an all-ones row and \(e_0+e_{N-1}\). In family C the input \(A\) is one all-ones row on eight sheets. The four \(B\) rows select bit 0 equal to 0, bit 0 equal to 1, bit 1 equal to 0 and bit 2 equal to 0, using the least significant bit first. Plane positions are consecutive, \(z_{a_j}=j\) and \(x_{b_j}=j\) before reflection. All entries use \(W_0=H=h\). These small examples test the identities and do not constitute a good asymptotic family.

\begin{table}[h]
\centering
\caption{Exact ranks and populations. The two ranks refer to the joined code. \(s\) is the number of code qubits in each width-one strip defined below, excluding extraction ancillas.}
\label{tab:finite}
\smallskip
\begin{tabular}{@{}lrrrrrrrrr@{}}
\toprule
Input & \(N\)&\(h\)&\(\ell\)&\(k\)&\(n_{\rm block}\)&\(n_{\rm add}\)&\(n_{\rm joint}\)& \((r_X,r_Z)\)&\(s\)\\\midrule
E&6&3&0&2&186&24&396&\((184,210)\)&52\\
E&6&3&2&2&186&128&500&\((232,266)\)&52\\
E&6&3&6&2&186&336&708&\((328,378)\)&52\\
E&6&7&0&2&794&48&1636&\((792,842)\)&100\\
E&8&4&0&4&408&40&856&\((404,448)\)&86\\
E&10&4&2&6&514&266&1294&\((608,680)\)&108\\
C&8&5&2&3&663&214&1540&\((704,833)\)&87\\
\bottomrule
\end{tabular}
\end{table}

\thm{Entropy and supported classes}
For each integer \(t=h-1,\ldots,h+\ell-1\) use \(W=\{t\le x<t+1\}\), deep left \(L=\{x<t\}\) and the remaining right side. The check list is tested directly for absence of any support meeting \(L\) and \(R\). If the full binary stabilizer array is \(G\), then
\begin{equation}
 S(U)=|U|-\operatorname{rank}G+\operatorname{rank}G_{\bar U}.
\end{equation}
Here \(G_{\bar U}\) restricts both Pauli components to columns outside \(U\). Indeed the dimension of the subgroup supported on \(U\) is the difference of the two ranks. Only that subgroup survives the partial trace of the normalized projector. Every tested strip gives \(I(L:R|W)=0\) and exactly \(k\) independent \(Z\) classes on \(W\). The latter is the rank gained by adjoining all \(Z\) centralizers supported on \(W\) to the \(Z\) check rows. The program also checks the fold on every old \(X\) check and basis test, every joined \(Z\) check, and the zero-fresh-support rank of S6.

\thm{Distance and a raw readout at \(p=10^{-3}\)}
In the first three cases an exact search excludes all old \(X,Z\) and joined \(Z\) logicals below weight seven and returns weight-seven witnesses. The search rule is given in S10. For the \(N=6\) blocks read the two vertical tests for \(e_1+e_3,e_1+e_2\). The three nonzero binary combinations have weights \((8,7,7)\) at \(h=3\) and \((16,15,15)\) at \(h=7\). With independent readout flips and otherwise ideal data, the probability either raw parity is wrong is
\begin{equation}
 1-\tfrac14\left[1+\textstyle\sum_{j=1}^3(1-2p)^{w_j}\right].
\end{equation}
Expanding the two even-parity indicators gives this expression including their shared sites. The values are \(1.0930\%\) and \(2.2673\%\). No decoding or storage error enters this calculation.

\sect{S9}{A finite circuit-distance certificate}
\lab{Tested}\quad For the first row of Table~\ref{tab:finite}, assign each of the 396 joined check generators its own ancilla at its support centroid. Shortened checks reuse that location before and after joining. Coincident coordinates label distinct local sites. The 396 code sites and 396 ancillas give 792 stationary qubits. The maximum CNOT length in these coordinates is \(0.637378\) or less.

\thm{Schedule}
For basis \(b\), prepare all old qubits in the positive \(b\) eigenstate, perform two old rounds, prepare the seam in \(X\), perform seven joint rounds, read the seam in \(X\), perform two old rounds and destructively read the old qubits in \(b\). Each round measures the \(X\) generators followed by the \(Z\) generators. With generators in file order, place a check in the earliest group disjoint from all checks already there. Execute each group with parallel ancilla resets, ordered CNOT layers and parallel readout. An \(X\) ancilla controls its CNOTs. A \(Z\) ancilla is the target. A propagating ancilla error leaves a suffix of this order on the data.

In a \(Z\) check, sites entering the height tests of S5 are data vertices and \(B\)-gaps. In an \(X\) check they are data vertices and \(A\)-gaps. In the tested order all other sites come first, then the relevant gaps in increasing sheet index, then data. The code fixes all ties. In the control, move the data vertex \(d_{2,0,0}\) followed by \(g^{a_0}_{2,0}\) to the end of the left \(b_0\)-plane star at \(i=2,z=0\). Here \(a_0,b_0\) are the all-ones rows. Apply this change on every occurrence of that generator.

\thm{Noise and detectors}
Each circuit has 678 ticks and 17,196 CNOTs. The model uses independent probability \(p=10^{-3}\) for a nonidentity uniform Pauli on each gate pair, a nonidentity single-qubit Pauli on each of 251,375 live idles, and a wrong bit at each of 4,640 resets and 4,640 readouts. Inactive ancillas carry no state. The serialized-circuit audit checks disjoint operations, complete noise coverage and deterministic detectors. A detector is a deterministic parity of measurement records in the ideal circuit.

Only the syndrome stream of the experiment basis \(b\) enters the detectors. Compare first-round \(b\) syndromes with preparation, then take repeated differences. At opening, compare old and corresponding lifted checks. A new \(Z\) check has no initial comparison. At release include the seam \(X\) results for the shortened \(X\) checks. Close with the final data parities. For \(b=X\) monitor two full-width horizontal tests, using both final data and released seam results when applicable. For \(b=Z\) monitor four old logicals and two matched products reconstructed from the first joint round. They span the indicated sectors by S5--S6. The \(X\) run has 2,208 detectors and two observables, the \(Z\) run 2,376 and six.

\thm{Definition}
The detector distance of one of these experiments is the smallest number of elementary fault locations whose Pauli and record flips change at least one monitored observable but no detector. In particular this definition involves the specified time boundaries, input states, observations and gate schedule.

\sect{S10}{Exhaustive search and reproducibility}
\lab{Proved}\quad Give every elementary error a binary syndrome column and a logical mask. In a minimum zero-syndrome subset of nonzero mask there is no proper nonempty zero-syndrome subset. If that subset had nonzero mask, it would be a shorter solution. Otherwise its complement would be. Fix the least index of a prospective solution as root. For any unfinished proper subset choose a violated detector. Some unchosen solution column must touch it. Branch on every eligible such column larger than the root. Reject a branch with more violated detectors than the remaining weight budget times the maximum column weight. This necessary condition cannot remove a solution. Iterating all roots exhausts the search. The same proof works for the static search using opposite-type checks as syndromes and a logical basis as the mask.

\thm{Two implementations}
The C search uses the violated detector with the fewest available incident candidates. All remaining members may be taken in any order after the root. The Python static search picks the first violated check. It branches on the least remaining member of the prospective solution on that check, removing already considered candidates from later branches there. Every completion has such a least member. Iterating the weight cap from one upward in the static search certifies minimality of the first witness.

\thm{Physical meaning of a column}
For these Clifford circuits, a physical Pauli error flips a binary subset of measurement records. Detector and observable flips add modulo two. A silent column can be deleted. Two equal columns cancel, even if they came from different locations. Thus every physical witness yields a subset of distinct nonzero signatures of no greater size. Searching freely over signatures also allows incompatible choices at one gate, which only enlarges the search space for the exclusion. Upper bounds are established separately by explicit witnesses at distinct physical locations. An undecomposed two-qubit Pauli is one fault.

\thm{Search results (TESTED)}
With Stim 1.16.0 \cite{stim} we generated each detector error model without decomposition, forbidding gauge detectors. Table~\ref{tab:excl} reports complete negative searches. Each subsequent search one weight higher returned a solution whose binary syndrome and nonzero observable mask were independently recomputed from the selected columns.
\begin{table}[h]
\centering
\caption{Exclusion certificates. Nodes count calls in the negative search, including roots. The solutions at the next weight need not coincide with the physical witnesses of S11.}
\label{tab:excl}
\smallskip
\begin{tabular}{@{}lrrrrr@{}}
\toprule
Order and basis & Terms & Excluded & Nodes & First positive weight & Mask\\\midrule
Ordered \(X\)&12\,956&1--6&288\,952\,522&7&2\\
Ordered \(Z\)&13\,596&1--6&267\,802\,809&7&2\\
Control \(X\)&12\,956&1--5&27\,868\,735&6&3\\\bottomrule
\end{tabular}
\end{table}

\thm{Scope}
The certificates use all noise locations in S9 and exactly the deterministic parities in the files. A different detector set, time boundary, gate implementation or preserved logical channel defines a different optimization. The nonzero probabilities specify support. The counts do not estimate failure probabilities.

\sect{S11}{Direct audit of physical faults}
\lab{Tested}\quad We checked the correspondence between the search columns and physical faults using a second propagation calculation on each serialized circuit. It uses Stim to parse the gates. Detector-model generation enters only for the final comparison.

\thm{Reverse calculation}
Attach a bit mask to each measured bit, toggling one position for every detector and monitored observable that uses it. Sweep the gates backwards, maintaining masks \(x_q,z_q\) for inserting \(X,Z\) on qubit \(q\) at the current time. Before a terminal \(Z\) measurement with mask \(h\) set \((x_q,z_q)=(h,0)\), and before an \(X\) measurement set \((0,h)\). A reset clears both masks. Crossing a CNOT with control \(a\) and target \(b\) updates
\begin{equation}
 x_a\leftarrow x_a\oplus x_b,\qquad z_b\leftarrow z_b\oplus z_a.
\end{equation}
These are the Pauli conjugation rules. Enumerate all 15 nonidentity combinations at each noisy CNOT and all three at each idle, with one flip per reset and readout. A separate pass checks live wires, disjoint gates, local coordinates and full noise coverage at each tick.

\thm{Physical signatures}
Each run has \(15(17\,196)+3(251\,375)+2(4\,640)=1\,021\,345\) elementary faults. The ordered and control \(X\) runs each have 331\,849 silent faults. The \(Z\) run has 332\,875. In each case the set of nonzero signatures is exactly the set of undecomposed model columns in Table~\ref{tab:excl}. No probability factorization is needed.

\begin{table}[h]
\centering
\caption{Physical witnesses. Site and tick numbers begin at zero. Listed readout flips occur at tick 677. The mask is the binary sum of the flipped observable indices encoded as powers of two. Every detector syndrome is zero.}
\smallskip
\begin{tabular}{@{}llrr@{}}
\toprule
Experiment & Final readout sites & Mask & Faults\\\midrule
Ordered \(X\)&28, 29, 30, 56, 57, 58, 174&2&7\\
Ordered \(Z\)&28, 31, 34, 56, 59, 62, 291&2&7\\
Control \(X\)&57, 58, 84, 85, 86 plus the hook below&3&6\\\bottomrule
\end{tabular}
\end{table}
In the control put \(Z\) on ancilla 726 immediately after the CNOT from 294 to 726 at tick 665. It propagates onto sites 56 and 180 in the final two couplings of that star. Five listed flips complete the logical. Both forward propagation in the generator and reverse propagation on the saved circuits verify the three witnesses. With S10 this gives distances \(7,7,6\).

\thm{Reproduction}
Run \texttt{check\_lattice.py} for S8. Compile \texttt{dsearch.c} and pass the executable path to \texttt{check\_circuits.py}. Run \texttt{audit.py} and \texttt{signatures.py} on the resulting files. The README gives the environment and commands. No private project files are needed.

\sect{S12}{Causal range, correctable boxes and arbitrary inputs}
\lab{Proved}\quad Fix a finite set of cells of \(\mathbb Z^D\), \(D\ge2\), with at most \(\nu\) code qubits per cell. The full code projector \(\Pi\ne0\) is a product of commuting projectors with support diameter at most \(g\) in the cell sup norm. Use positive integer bounds \(g,\nu\). A gap of \(g\) empty or excluded layers leaves a minimum coordinate difference of \(g+1\). There is no periodic shortcut. All operator compressions on fewer than \(d\) sites are scalar.

\thm{Channel reduction}
Let \(R=\{x\ge0\}\), \(S_w=\{-w\le x<0\}\), and \(U=\{x<-w\}\). The initial state is \(\omega_{E,\mathrm{code}}\otimes\tau_{\mathrm{extra}}\) with \(\omega\) supported on the code and arbitrary finite reference \(E\). Extras include initially independent apparatus and classical storage. The joint state \(\tau\) can have correlations across the plane. The receiver holds all systems on the right, including measurement records. A recorded measurement is a channel to quantum and classical outputs. Each step may be a product of channels on disjoint registers whose supports have bounded normal span. In a round the successive spans sum to at most \(c\). The same argument applies to any global channel with the specified backward causal support.

Pull back an arbitrary effect on the receiver by the adjoint circuit. Unitality on omitted locations leaves the effect supported on \(RS_{cT}\) and extras there. Equivalently the reduced output is a channel on this input region, as can be seen by filling the omitted inputs with a fixed state. The marginal of the extras is independent and can be supplied within the channel. Thus
\begin{equation}
 I(E:R_T)-I(E:R)\le I(E:RS_{cT})-I(E:R)=I(E:S_{cT}|R).
\end{equation}
This includes SWAPs, transversal layers and local feedforward. It excludes uncharged postselection and incoming remote classical data. For \(T=0\) the gain vanishes.

\thm{Correctable boxes}
Use the normalized purification of S1 and the leakage \(\lambda\) of S2. For a box with each side at most \(b\), peeling \(g\) layers from every face removes at most \(2D\nu gb^{D-1}\) qubits, by summing the face slabs. If this is less than \(d\), let \(K\) be the core, \(V\) the exterior. The shell is correctable, hence \(\lambda(KV)=2k\) by purity. The core is smaller, possibly empty. Induction and Eq.~(\ref{eq:union}) give \(2k\le\lambda(K)+\lambda(V)=\lambda(V)\), so the box is correctable. This is the box argument of Refs.~\cite{bpt,hp}. Missing cells only lower the count.

\thm{Transferring exact zeros}
For the normalized purification \(\lvert\Psi\rangle=2^{-k/2}\sum_i\lvert i\rangle_Q\lvert\bar i\rangle\), assume \(I(Q:Y|X)=0\). Purify any code-supported state as \(\sum_i\lvert v_i\rangle_{ED}\lvert\bar i\rangle\), with \(D\) here a disposable auxiliary register. Apply the filter \(\lvert i\rangle\mapsto a\lvert v_i\rangle\) on \(Q\) with \(a>0\) small enough to be a contraction. Complete it to a trace-preserving instrument with flag \(J\). Then \(0\ge I(JED:Y|X)\ge\sum_j p_j I(ED:Y|X)_{j}\ge0\). The success probability is positive. Tracing out the auxiliary gives \(I(E:Y|X)=0\) in the desired state. This argument transfers exact zeros only. The filter is a proof device and is absent from the protocol.

\sect{S13}{A partition with opposite boundary conditions}
\lab{Proved}\quad In three dimensions define \(A_w\) as the maximum number of occupied transverse cells in any single code layer of \(S_{\max(w,2g)}\). Below write \(A=A_w\). For \(d>54\nu g^3\) choose \(b\) maximal with \(6\nu gb^2<d\), so \(b\ge3g\) and \(p=b+g\ge\sqrt{d/(6\nu g)}\). Take \(w\ge2g\), \(m=\lceil w/p\rceil\).

\thm{Intervals}
Use half-open intervals of integer cells. In the normal direction tile \([-w,0)\) from left to right as \(G_0,J_1,G_1,J_2,\ldots,G_{m-1},J_m\). The gaps \(G_i\) have length \(g\). Give each \(J_i\) an integer length in \([g,b]\) with sum \(w-mg\). This is possible because \(w\le mp\), and for \(m\ge2\), \(w>(m-1)p\ge2mg\). The case \(m=1\) follows from the assumed minimum width.

For each tangential coordinate \(u=y,z\) use intervals \(I_u=[jp+s_u,jp+s_u+b)\) for all integers \(j\), with complementary gaps \(G_u\) of width \(g\). Independently choose \(s_y,s_z\) uniformly modulo \(p\). A tilde removes \(g\) cells at both ends of an interval, leaving the empty set if its length is at most \(2g\). Products in the following table run over all component intervals.

\begin{center}
\begin{tabular}{@{}lllll@{}}
\toprule
Family & \(x\) & \(y\) & \(z\) & Separation from an exterior\\\midrule
Boxes \(B\) & \(J_i\)& \(I_y\)& \(I_z\)& \(U\)\\
Plates \(P_x\)& \(G_i\)& \(\widetilde I_y\)& \(\widetilde I_z\)& \(R\)\\
Plates \(P_y\)& \(\widetilde J_i\)& \(G_y\)& \(\widetilde I_z\)& \(R\)\\
Plates \(P_z\)& \(\widetilde J_i\)& \(\widetilde I_y\)& \(G_z\)& \(R\)\\\bottomrule
\end{tabular}
\end{center}
Every piece is a box of side at most \(b\). Distinct boxes in \(B\) are separated by at least \(g\) intervening cells on one axis. Parallel plates are separated since even the shortest normal interval has length \(g\). Orthogonal plates have a gap versus a trimmed interval along a normal of one of the plates. Thus \(P=P_x\cup P_y\cup P_z\) and \(B\) are separately correctable. The initial gap separates \(B\) from \(U\). The last \(J_m\) separates \(P_x\) from \(R\), and trimming separates the other plates from \(R\).

\thm{Remainder count}
Let \(F=S_w\setminus(B\cup P)\). In a normal gap, failure to lie in the plate requires at least one transverse coordinate outside its trimmed interior, probability at most \(6g/p\). Within the trimmed-off ends of \(J_i\), failure to lie in a box requires a transverse gap, probability at most \(2g/p\). In \(\widetilde J_i\) there are two disjoint possibilities. Either \(y\) is in a gap and \(z\) outside a trimmed interior, or \(y\) is in an interior trim and \(z\) in a gap. Their combined probability is \(5g^2/p^2\). Summing per occupied cell gives
\begin{equation}
 \mathbb E|F|\le \nu A\left[mg\frac{6g}{p}+2mg\frac{2g}{p}
               +w\frac{5g^2}{p^2}\right]
 \le \nu A\left[\frac{10g^2}{p}+\frac{15wg^2}{p^2}\right].
 \label{eq:count}
\end{equation}
A minimizing shift does at least as well. No uniformly filled rectangular cross section is required.

\sect{S14}{Finite slab theorem and decoding criterion}
\lab{Proved}\quad With the partition of S13, separation and correctability imply
\begin{align}
 I(Q:P|R)&=\lambda(RP)-\lambda(R)\le\lambda(P)=0,\\
 I(Q:B|RPF)&=I(Q:B|U)=\lambda(UB)-\lambda(U)\le\lambda(B)=0.
\end{align}
The middle equality uses purity of \(QUBPFR\). Both zeros transfer by S12. Expand \(I(E:S_w|R)\) in order \(P,F,B\). The result is \(I(E:F|RP)\le2|F|\), using the upper and lower bounds on conditional entropy. Equation~(\ref{eq:count}) gives
\begin{equation}
 I(E:S_w|R)\le 20\sqrt6\,\nu^{3/2}g^{5/2} A_w/\sqrt d
                     +180\nu^2g^3 A_w w/d .
\end{equation}
For \(0<w<2g\), monotonicity under enlargement to \(S_{2g}\) preserves \(A_w\). When \(d>54\nu g^3\), the second term evaluated at \(2g\) is at most the first. Doubling the first coefficient therefore suffices uniformly. For \(d\le54\nu g^3\), use \(I(E:S_w|R)\le2\nu A_w w\le108\nu^2g^3 A_w w/d\). The empty slab costs zero.

\thm{General dimension}
Let \(a=D-1\), \(\xi=d^{1/a}\), \(q=(2D\nu g)^{1/a}\). For \(\xi>3gq\) take maximal integer \(b\) with \(2D\nu gb^a<d\), giving \(p\ge\xi/q\). Replace the squares by products of \(a\) interiors. For each plate, exactly one axis is in a gap and all other axes are in trimmed interiors. Separation and the entropy argument are unchanged. The three probabilities of S13 are at most \(3ag/p,ag/p,3a(a-1)g^2/p^2\), respectively. The last bound counts an ordered pair, first a gap and then another coordinate outside a trimmed interior. Hence
\begin{equation}
 |F|\le\nu A_w g^2\left[5a/p+a(3D-1)w/p^2\right]
\end{equation}
for some shift. Enlarging thin slabs as above and using \(2\nu A_w w\) for \(\xi\le3gq\) proves
\begin{align}
 I(E:S_w|R)&\le C'_1 A_w/\xi+C'_2 A_w w/\xi^2,\\
 C'_1&=a[10+4(3D-1)/3]\,\nu g^2q,\qquad
 C'_2=\max\{2a(3D-1),18\}\nu g^2q^2.
\end{align}
S13 uses a sharper interior count in three dimensions.

\thm{Entanglement recovery}
For a maximally mixed \(r\)-qubit reference \(E\), decode the right side to \(D'\) of the same size. Let \(f\) be the overlap with the target maximally entangled state. Its overlap with \(\rho_E\otimes\rho_{D'}\) is \(4^{-r}\). Relative entropy decreases under the two-outcome test of that projector. Thus \(I(E:R_T)\ge I(E:D')\ge2rf-h_2(f)\). Subtract the actual initial \(I(E:R)\) if nonzero. For exact delivery from zero initial information, divide the bounds by two and use \(20\sqrt6\,\nu^{3/2}g^{5/2}\le90\nu^2g^3\). A register already lost to the receiver before time \(T\) is not counted.

\sect{S15}{Boundary access, transport and the size of a block}
\lab{Proved}\quad Use the family in S4--S7 with \(W=W_0\), \(W,H=\Theta(N)\) and \(k=\Theta(N)\). Assign each midpoint to the cell of its lower integer coordinate. The \(x\) columns have constant cell density. A constant number of slots per cell suffices even with duplicated species. Each full column contains all the vertical tests of S5. A proper nonempty end slice and its complement each reveal \(k\) bits to the normalized purification by measuring those tests on the system and their transposes on the reference. Their two informations sum to \(2k\), proving equality. The same reasoning applies after any rigid translation. A block contributes \(0,k,2k\) bits as respectively none, part or all of its columns reach the receiver.

\thm{Previously staged register}
An explicit isometry for the short-time quantum example, in logical coordinates, is
\begin{equation}
 V|\psi\rangle=2^{-k}\sum_{a,b\in\mathbb F_2^k}
 |a\rangle_L|b\rangle_{L'}(X^aZ^b|\psi\rangle)_R.
 \label{eq:staged}
\end{equation}
Here \(L,L'\) denote two distinct left blocks. Use the full product of the three codes as the ambient commuting-projector code. The isometry specifies inputs within that code, without imposing extra local constraints. On tracing out the left registers the right undergoes the completely depolarizing Pauli average \cite{pad}, so it has zero mutual information with any reference. The complement of the right can recover the input by erasure correction. After the two face swaps, measure the two complete commuting key labels in the received columns and invert the corresponding Pauli on the right. Every outcome returns the input with its reference intact. This saturates the first term for quantum recoverability under the stated initial-state condition. Neither charging the preparation of \(V\) nor requiring an initially independent sender is equivalent to that condition.

\thm{Motion coordinates}
Right and left roles have two distinct slots each. In cycle \(s\to s+1\) move every occupied role from slot \(s\bmod2\) into a freshly reset slot \((s+1)\bmod2\) one cell along its direction. Adjacent swaps act on distinct wires. If required, even and odd bonds may execute in separate sublayers. For width \(W\), index the trains by \(j=1,2,\ldots\) and place them at
\begin{equation}
 [s-jW,s-(j-1)W),\quad [(j-1)W+\eta-s,jW+\eta-s),\quad \eta=W\bmod2 .
\end{equation}
Matched blocks coincide at \(2s=(2j-1)W+\eta\). Other pairs pass without interacting. Gate-free transport completes \(\lfloor s/W\rfloor\) rightward blocks per lane and \(\lfloor(s-\eta)/W\rfloor\) leftward for \(s\ge\eta\) with enough initial blocks. The offset is unnecessary for pure transport. At \(N=6,W=H=3,k=2,d=7\) the steady per-direction ratio \(rd/(As)\) is \(14/54\) for one lane, per translation cycle. It excludes decoder time and counts cell area, with distinct hardware slots for each role.

\thm{Packed cubes}
For \(k\ge a L^3/d\), \(a>0\), the fraction accessible as common bits in one face of area \(O(L^2)\) at distance \(\Omega(d)\) is \(O(\sqrt d/L)\) by S2. If all \(k>0\) bits are accessible, \(L=O(\sqrt d)\), while the first-bit obstruction forces \(L=\Omega(\sqrt d)\). For \(k=\Theta(L^3/d)\) this gives \(k=\Theta(\sqrt d)\).

\sect{S16}{A moving memory with noisy local operations}
\lab{Proved}\quad This statement concerns fixed Clifford transport with ideal encoded inputs and an ideal terminal recovery. It does not require a sliding-window assumption. Suppose each cell has the constant number of local slots and couplers needed to execute S15 and measure any translated block check. Checks have bounded weight and incidence, so coloring their overlap graph permits a constant-depth extraction cycle. Give each check a reset ancilla. For \(X\) use a control ancilla and for \(Z\) a target ancilla. A transversal CNOT between identical blocks is optional, with at most one such gate per block. Judge a gated pair by joint recovery. For pure transport the receiver recovers each delivered block from its own records.

\thm{Noise}
For any set of \(u\) specified elementary locations, the probability all are faulty is at most \(p^u\). Faults are Paulis after gates or idles, incorrect preparations or flipped reported bits. Include destination resets and all elementary gates of the swaps. Require reliable classical storage and local forwarding of acquired records. In this model the records can travel with the data at constant velocity with growing local classical storage. No efficient or instantaneous classical inference is presumed. The argument below follows the connected-component method for sparse stabilizer memories \cite{gott}.

\thm{Detector equations}
Use binary Pauli coordinates following the data. A translation is the identity on continuing wires. A fresh slot is reset before reuse, so a residual error on a discarded slot does not propagate across cycles. For each memory or pair let \(H\) map a Pauli to its syndrome. The ideal operation \(F_t\) is the identity or transversal CNOT, with \(HF_t=B_t H\) for the corresponding sparse syndrome update. Write \(e_t\) for the data increment in cycle \(t\), \(m_t\) for the difference between the recorded and end-of-cycle syndromes. With \(z_0=y_0=m_0=0\),
\begin{align}
 z_t&=F_t z_{t-1}+e_t,\qquad y_t=H z_t+m_t,\\
 D_t&=y_t+B_t y_{t-1}=He_t+m_t+B_t m_{t-1}.
\end{align}
Append one perfect syndrome at the decoder with no increment. Each individual fault contributes bounded weight to \(e_t,m_t\) by bounded circuit depth. Preexisting Paulis persist through ideal check measurements, changing only the appropriate syndrome. Thus each elementary location affects a bounded set of detector rows, and each row depends on boundedly many locations. This includes faults after the last coupling in a round.

\thm{Counting}
Join locations capable of affecting the same row. Let \(D_0\ge2\) bound this graph's degree. Infer a minimum-location fault explanation. In each connected component of the union of actual and inferred faulty locations the difference has zero detectors. The recurrence forces zero final syndrome there. Replacing the explanation on that component by the actual faults would remain feasible, so at least half of its locations were actually faulty. A single location contributes to at most a constant \(h\) final data sites, since later cycles only translate wires or apply at most one transversal gate. A logical failure therefore requires a component of size \(u\ge d/h\). A doubled spanning-tree walk gives at most \(M D_0^{2u}\) candidate sets at \(M\) locations. Consequently
\begin{equation}
 \Pr(\mathrm{failure})\le M\sum_{u\ge\lceil d/h\rceil}(2D_0^2\sqrt p)^u.
\end{equation}
This decays exponentially for polynomial \(M\) and sufficiently small fixed \(p\). The estimate supplies no practical threshold at \(10^{-3}\). Cross-block couplings outside the specified schedule, lost records and repeated gates involving many partners require further analysis.

\sect{S17}{Recomputing the slab profiles}
\lab{Tested}\quad The program \texttt{scan/rescan.py} reconstructs the supplied CSS layouts, then uses independent integer elimination to recompute both prefix and suffix ranks in all three directions. For \(X\) any subset of physical sites let \(h(X)\) be the sum of the ranks of the binary \(X\) and \(Z\) check matrices restricted to columns in \(X\). The stabilizer entropy formula of S8 and purification give
\begin{equation}
 \lambda(X)=k+2|X|-n+h(X^c)-h(X).
\end{equation}
This also counts independent logical Pauli classes supported on \(X\), by subtracting the dimension of the supported stabilizers from the supported centralizer. Spatially duplicated classes are possible \cite{yc}. For integer doubled coordinates \(u\) set \(f(t)=\lambda(\{u\ge t\})\). Then \(I(Q:S_w|R)=f(t-2w)-f(t)\). Each prefix and suffix rank is found by inserting columns in sorted or reverse order. All 105 profiles, extents and normalization areas agree with the archived data.

\thm{Enumeration}
On an axis with extrema \(l,h\), take \(t=l,\ldots,h+1\) and \(2w=1,\ldots,h-l+1\). Extend \(f(t)=2k\) below the minimum. This convention includes empty end regions and repeated intersections with the finite array. The total counts are geometric tests, not independent statistical samples. With duplicate layout names removed the enumeration gives
\begin{center}
\begin{tabular}{@{}lrrr@{}}
\toprule
Set & Layouts & Configurations & Positive gain\\\midrule
Layer blocks, joins and direct sums &25&43\,490&37\,162\\
Toric controls &10&4\,026&2\,695\\\midrule
All &35&47\,516&39\,857\\\bottomrule
\end{tabular}
\end{center}

\thm{Which area and which distance?}
The numerical convention uses \(A_*=\max_t\#\{q:t\le u_q<t+2\}\), the maximum population in a unit-thick layer over the full layout. It absorbs density, unlike the cell area \(A_w\) in S13. The supplied input \(d_*\) is a nominal distance or an explicit upper bound, with entries through 19. In particular several endpoint stacks use \(2H+1\) from a logical representative. Replacing an actual distance by an upper bound makes the trial inequality harder. The sweep checks the reported inputs and does not independently certify all distances. Toric layouts have periodic identifications and serve as rank controls outside the open-plane assumptions.

For each \(I=f(t-2w)-f(t)\), the empirical envelope is
\begin{equation}
 I\le0.10\,A_*/\sqrt{d_*}+0.45\,A_*w/d_*.
\end{equation}
The script checks it with integer arithmetic. If \(z=40d_* I-9 A_*(2w)>0\), it requires \(z^2\le16A_*^2d_*\). No comparison failed. The maximum ratio to this envelope is \(0.96284\) rounded. With the second coefficient fixed at \(0.45\), the first must be at least \(0.093123\) on this data set. The binding case is the 64-sheet stack with width and height three. The coefficients were selected on these data. They neither validate the exponent asymptotically nor estimate a general threshold.

Figure 2(b) uses the reverse half-space profile of \texttt{conv\_x4\_stack8} with four width-four blocks, one spacing between blocks, and 16 total logical qubits. The displacement axis advances in half-cell units. The graph is an ideal geometric translation.

\sect{S18}{Moving-gate and Bell-pair certificates}
\lab{Tested}\quad These experiments use two identical 186-site blocks from the first row of Table~\ref{tab:finite} before joining. For each \(X\) or \(Z\) readout sector the simulation tracks errors of the opposite Pauli type. Independent flips with \(p=10^{-3}\) are allowed on live data before each syndrome round, on each reported syndrome bit, on moved data after a SWAP and before a transversal gate on both blocks. Checks are phenomenological Pauli measurements. The other sector's checks remove incompatible predictions. This differs from the ancilla circuits in S9.

\thm{Programs}
Bell experiments prepare one block in the physical \(X\) basis and the other in \(Z\), with zero or one initial syndrome round, a transversal CNOT, one post-gate round, a final data flip layer and noisy destructive readout. Two matched products are observed. For the other experiments both inputs are prepared in the readout basis. One block takes three moves in and three out with one check round after each move. Readout is ideal with four observables. The short experiment uses one initial round, one after the gate and one final round. The long one uses \(2,7,2\). The train uses three alternating CNOTs with one round after each and one initial and final round. Registers are fresh. This simulates one moving partner, without hardware reuse or noise correlations between different pairs.

\begin{table}[h]
\centering
\caption{New exhaustive searches. Counts of detector rows and undecomposed mechanisms are per sector. The last columns give the search nodes excluding weights one through six. All ten distances equal seven.}
\smallskip
\begin{tabular}{@{}lrrrr@{}}
\toprule
Program & Detectors & Terms & \(Z\) nodes & \(X\) nodes\\\midrule
Bell, no pre-round &184&464&59\,786&59\,489\\
Bell, one pre-round &460&1\,454&2\,059\,175&2\,862\,903\\
Moving CNOT, short &1\,840&5\,190&3\,956\,277&4\,176\,152\\
Three CNOTs &2\,208&6\,674&8\,688\,345&8\,932\,243\\
Moving CNOT, long &3\,312&9\,638&5\,821\,288&6\,044\,801\\\bottomrule
\end{tabular}
\end{table}

\thm{Independent lower-bound check}
Reduce terminal check parities by the recorded detector rows. For moving programs all 184 final check parities of the observed type reduce to zero. For Bell programs the 92 sums of corresponding checks do so. Each reported observable differs from its final logical parity by a detector combination. These row tests pass in all ten models. Under the specified noise, a single fault affects final data only at one common within-block index, possibly on both blocks. Syndrome readout faults change no final data. Thus with silent detectors a flipped observable would require a nontrivial undetected error in one final block, or in the binary sum of the Bell blocks. S8 gives weight at least seven in either case.

\thm{Physical witnesses}
Zero-based indices on the stationary block are \(13,16,19,26,29,32,135\) for \(Z\) readout and \(13,14,15,26,27,28,81\) for \(X\). Flip those readouts for Bell programs or the same data sites before the last syndrome round otherwise. \texttt{motion/certify.py} checks these witnesses, the detector-row reductions and the S10 searches. The retained detector lists need not contain every possible deterministic parity. The certificates apply exactly to the files provided.

\sect{S19}{Time accounting and reproducibility}
\lab{Proved}\quad A separate conditional result applies with unrestricted classical communication. Suppose the input is separable across sender plus reference versus receiver, with no shared ancillary entanglement. Assume the only nonlocal operations are isolated parity windows. On each refined outcome branch, the effective window on the input block codes factors as local operations and \(k_j\) projections of the form
\begin{equation}
 \tfrac12(\identity\otimes\identity\pm P_L\otimes P_R).
\end{equation}
The two blocks start in a product code space, so inserting the corresponding code projector costs operator Schmidt rank one. S6 is an example of this factorization up to a branch scalar. The protocol must allow this replacement on each branch, with no additional shared resource escaping a window. Surgery and gauging implement such logical measurements under appropriate conditions \cite{horsman,gauging}.

\thm{Counting a restricted family of windows}
During each counted slice of window \(j\), require the two halves of each measured product to be equivalent nontrivial logical operators in a local commuting-projector code of distance at least \(d\). Require all active half-labels to be independent and jointly readable. Suppose each window occupies at least \(\tau\) such slices. For maximum strip area \(A\), S2 gives on each branch
\begin{equation}
 \tau\sum_j k_j\le\sum_{t=1}^T s_t\le C AT/\sqrt d .
\end{equation}
A parity projection has operator Schmidt rank at most two. Refining local operations into pure branches and expanding projections gives Schmidt rank at most \(2^{\sum_j k_j}\) on each output branch starting from a product vector. A normalized vector of Schmidt rank \(K\) has squared overlap at most \(K/2^r\) with \(r\) Bell pairs by Cauchy--Schwarz. Local decoding and averaging over refined branches preserve the resulting upper bound. Hence exact delivery of \(r\) qubits requires \(r\le\max_{\mathrm{branches}}\sum_j k_j\). For \(\tau=\Omega(d)\) this implies \(rd^{3/2}=O(AT)\). Here the residence time is a hypothesis. Fault distance alone has not been used to infer it for arbitrary protocols.

\thm{Reproduction and scope}
\lab{Tested}\quad Run \texttt{scan/rescan.py} to rebuild the geometric sweeps of S17. Run \texttt{motion/certify.py} with the \texttt{--solver} option pointing to the compiled S10 solver. The serialized sector circuits and JSON files record both detector-model solutions and explicit physical witnesses. The longer \(Z\) programs with incomplete lower bounds in the earlier run are included, as is the previously unrun long \(X\) program. No time-limited solver status is used as an exclusion.

For Eq.~(\ref{eq:staged}) a separate integer-amplitude test \texttt{motion/keys.py} uses \(k=2\) and a maximally entangled input. Before division by the squared norm 64, the reference--receiver marginal is \(4\identity_{16}\). All 16 key branches recover the same Bell vector after the indicated inverse. This test concerns the logical isometry. It includes neither the preparation time nor a noisy implementation of the key readouts.

\clearpage
\pdfbookmark[1]{Static geometry and references}{staticref}
\begin{figure}[!ht]
\centering
\includegraphics[width=.47\linewidth]{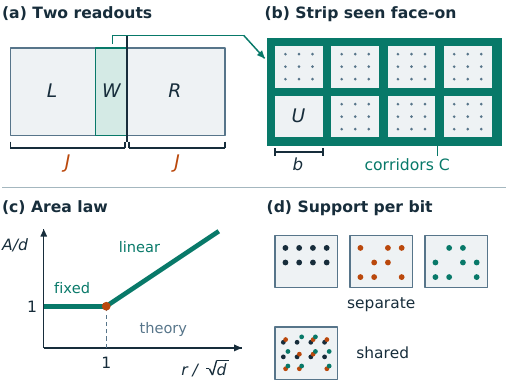}\hfill
\includegraphics[width=.47\linewidth]{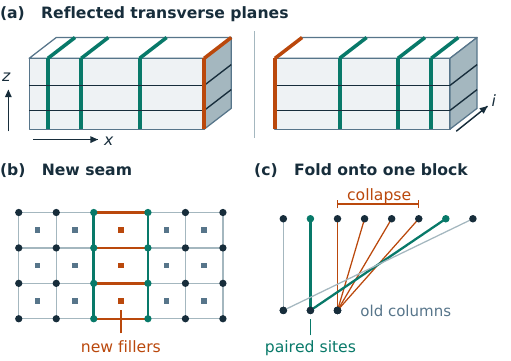}
\caption{\small Static geometry of S1--S7. Left, either side reads the sector label \(J\). A grid of separated correctable islands leaves corridors \(C\). The theoretical curve plots \(\max(1,r/\sqrt d)\) in normalized units. Separate supports and a common footprint are compared schematically. Right, reversing the transverse planes preserves their incidences under reflection. At contact, new fillers continue each sheet. For two extra columns the fold sends the eight columns to \(0,1,2,2,2,2,1,0\).}
\end{figure}